\documentclass[10pt,letterpaper]{article}
\usepackage[top=0.85in,left=2.75in,footskip=0.75in]{geometry}

\usepackage{amsmath,amssymb}
\usepackage{amsfonts}
\usepackage{mathtools}
\usepackage{booktabs}
\usepackage{algorithm}
\usepackage{algpseudocode}
\usepackage[linkcolor = blue, citecolor = blue, urlcolor = blue, colorlinks = true]{hyperref}

\usepackage{placeins}
\PassOptionsToPackage{table}{xcolor}

\usepackage{changepage}

\usepackage{textcomp,marvosym}

\usepackage{cite}

\usepackage{nameref,hyperref}

\usepackage[nopatch=eqnum]{microtype}
\DisableLigatures[f]{encoding = *, family = * }

\usepackage[table]{xcolor}
\usepackage{array}

\newcolumntype{+}{!{\vrule width 2pt}}

\newlength\savedwidth

\raggedright
\usepackage[aboveskip=1pt,labelfont=bf,labelsep=period,justification=raggedright,singlelinecheck=off]{caption}

\makeatletter
\renewcommand{\@biblabel}[1]{\quad#1.}
\makeatother

\usepackage{lastpage,fancyhdr,graphicx}
\usepackage{epstopdf}
\usepackage{bm}
\fancyheadoffset[L]{2.25in}
\fancyfootoffset[L]{2.25in}
\newcommand{\E}{\mathbb{E}}
\newcommand{\R}{\mathbb{R}}
\newcommand{\MMD}{\mathrm{MMD}}

\newcommand{\grpp}{g_{PP}(r)}
\newcommand{\grqq}{g_{QQ}(r)}
\newcommand{\grpq}{g_{PQ}(r)}

\newcommand{\dd}{\mathrm{d}}

\begin{document}
\vspace*{0.2in}

\begin{flushleft}
{\Large
\textbf{Agnostic detection of phase boundaries via maximum mean discrepancy}
}
\\
\bigskip
\textit{Short title:} Detection of phase boundaries via MMD\\
Calvin C. Bakker\textsuperscript{1*},
Luca Giomi\textsuperscript{1}
\\
\bigskip
\textbf{1} Instituut-Lorentz for Theoretical Physics, Universiteit Leiden,
P.O.~Box~9506, 2300~RA Leiden, The Netherlands
\\
\bigskip

* bakker@lorentz.leidenuniv.nl

\end{flushleft}

\section*{Abstract}
Many models in biology and complexity-science lie in a regime of computational phenomenology: their rules are fully specified, but the macroscopic behavior they produce must be discovered through simulation rather than analytical derivation.
Central questions for these models are whether qualitative changes occur as parameters are varied, and where novel phenomena emerge. Answering these require tools that detect transitions without presupposing their form, since the phenomena of interest may be emergent, multiscale, or unexpected, and thus fall outside the scope of traditional approaches based on order parameters and other descriptors rooted in a pre-existing knowledge of the phenomena. For this purpose we introduce a order-parameter agnostic method for detecting phase transitions. At each parameter value, raw system states such as snapshots, trajectories, or fields are mapped by an embedding to feature vectors, defining a per-parameter distribution in a feature space. Maximum mean discrepancy is then used to compute distances between distributions; signaling transitions where magnitudes change. The design choice to capture transitions through embeddings occupies a deliberate middle ground between defining order-parameters and learning features through machine-learning techniques. Thus providing a method that is both agnostic and interpretable. We demonstrate the method on four systems of increasing complexity: the Ising model, logistic map, Gray--Scott reaction--diffusion model, and cellular Potts model.  Across these systems the same pipeline reproduces known transitions and uncovers new structure. We propose an order-parameter agnostic workflow for computational phenomenology, in which non‑trivial regions of parameter space are identified, and where physical understanding and theory can be developed thereafter.

\section*{Author summary}
Various open problems in quantitative biology and biophysics rely on the use of computational models. Whether based on bottom-up strategies, such as in models of cells, or top-down approaches, as in reaction-diffusion systems, these models generally present a classification challenge: how does the behavior of the model depend upon its adjustable parameters? And how many distinct behaviors can be identified across the entire parameter space?
In the study of phase transitions, the same challenge is addressed introducing a vocabulary of descriptors, such as order parameters and correlation functions, rooted into the pre-existing knowledge of the physical phenomena at play. If the same knowledge is unavailable -- as it often occurs in quantitative biology and biophysics --
machine-learning provides an alternative to autonomously learn and classify behaviors, but introduces an opaque layer between computational models and the phenomena these are meant to rationalize.
In this work we present a method in which each parameter setting is represented as a distribution of feature vectors through an \emph{embedding}, where distances between distributions are measured to detect phase transitions.
Our method occupies a deliberate middle ground between these two extrema, thus offering a methodologically transparent route to the autonomous and agnostic detection of phase boundaries.

\clearpage
\newgeometry{top=0.85in,left=1in,right=1in,footskip=0.75in}

\section*{Introduction}
\label{sec:introduction}

\subsection*{The phase boundaries detection problem}
\label{sec:intro:problem}

The physics of living materials, such as tissues, cell layers, biofilms, etc., has inherited from condensed matter physics both the necessity of exploring and classifying different phases of matter and the conceptual and numerical toolkit required to accomplish this task. The latter comprises a wide spectrum of problem-specific descriptors, such as order parameters, correlation functions, structure factors, etc. The effectiveness of these descriptors, on the other hand, is often rooted in pre-existing knowledge of the physical system under investigation: e.g., detecting spontaneous symmetry breaking requires the awareness that such a symmetry exists in the first place. Although condensed matter physics is not devoid of problems where this approach also becomes challenging -- e.g., spin glasses, amorphous materials and other macroscopically disordered systems -- deciphering the emergent properties of matter requires extrapolating the macroscopic behavior of the system from only minimal knowledge of the dynamics of its building blocks.

In living materials, by contrast, the same microscopic knowledge is often not available, even when microscopic models are. The cellular Potts model (CPM) provides a clear illustration of this limitation~\cite{graner1992,glazier1993}. In the CPM, cells are represented as random clusters of pixels, whose dynamics and shape emerge from an algorithmic update rule rather than a tractable partition function. In this case, the complexity of describing the system is compounded by \emph{layered emergence}: the building blocks (cells) are themselves the outcome of an emergent behavior originating at the subcellular scale, while their collective behavior arises as a {\em second layer} of emergence. These circumstances, which are unique to biological matter, create the need for an agnostic approach to phase detection; i.e., despite the model being fully specified, its phase behavior must be reconstructed through a direct exploration of its phase space, without relying on descriptors already tailored to the model's microscopic behavior.

To further illustrate the problem, consider as an example that an existing model of, say, collective cell migration is augmented with additional terms aimed at reproducing a specific cellular signal, such as the Rac1/RhoA system~\cite{lawson2018}. Assessing how this variation affects the behavior of the model requires comparing the outcome of a potentially large set of numerical simulations with an existing one, serving as a control case, or defining new descriptors designed for capturing the role of Rac1/RhoA, such as the density of actin comprising the lamellipodium or its global polarity. Both choices, however, commit the analysis to a predefined set of observables, which could in principle remain blind to qualitative changes in, say, the cell shape or the statistics of rare events. The risk is not only missing a phase boundary; it is pre-empting the discovery of unexpected phenomena that the extension might generate. A possible alternative workflow implies the following: {\em 1)} perform time-consuming parameter sweeps; {\em 2)} visually inspect the generated data to find signatures of a departure from the expected behavior; {\em 3)} refine the analysis until a qualitatively satisfactory outcome is obtained. Evidently, this approach does not scale to high-dimensional parameter spaces, large parameter sweeps, or applications where the qualitative change is subtle.  Even in problems whose formulation is more traditional and less algorithmic -- e.g., based on nonlinear or delayed partial differential equations, as in reaction-diffusion systems or control problems -- detecting transitions, crossover phenomena and, more generally, changes in the macroscopic behavior that are significant but subtle is a challenge that motivates the development of novel and agnostic approaches to the detection of phase boundaries, where the terminology ``phase'' is here and throughout this paper used in a broader sense than its strict thermodynamic meaning.

In the following, we present an alternative approach to phase boundary detection based on the notion of {\em maximum mean discrepancy} (MMD). Originally introduced by Gretton {\em et al.} for two-sample hypothesis testing~\cite{gretton2012}, the MMD has since found applications in areas including generative modeling, econometrics, and bioinformatics~\cite{binkowski2018demystifying,liu2019jointly,borgwardt2006integrating,alden2025signature}. Our approach consists of embedding the configurations sampled from a generic model into an abstract {\em feature space} and using the MMD to map out the {\em distance} between these configurations. By applying this method to a diversified set of models, from the Ising model to the Gray–Scott model of pattern formation, we then show that the MMD of two configurations that belong in different phases exhibits specific transitional signatures, which allows an accurate and completely agnostic reconstruction of phase boundaries.

\subsection*{Phases as distributions in feature space}

\begin{figure}[t]
  \centering
  \includegraphics[width=\linewidth]{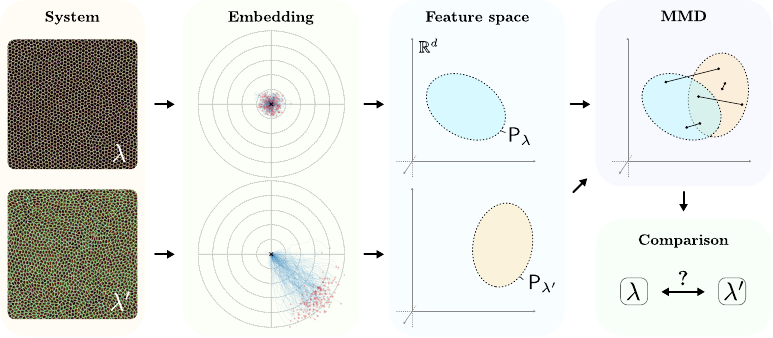}
  \caption{
    Pipeline overview. Two systems at parameter values $\lambda$ and $\lambda'$ are embedded into feature space, producing empirical distributions $\mathsf{P}_\lambda$ and $\mathsf{P}_{\lambda'}$. The MMD between these distributions quantifies how much the dynamics differ, indicating a potential phase transition without requiring a predefined order parameter.}
  \label{fig:pipeline}
\end{figure}

\label{sec:intro:distributions}

Consider a generic model whose behavior is controlled by a finite set of parameters, $\lambda=\{\lambda_{1},\,\lambda_{2}\ldots\,\lambda_{N}\}$, where $N$ is an integer. Each parameter configuration $\lambda$ produces some macroscopic state of the model with certain behavior: i.e. $s\in\mathcal{S}$, with $\mathcal{S}$ the phase space of the model. A small perturbation of the parameters, i.e. $\lambda\rightarrow\lambda'$, yields a new state $s'\in\mathcal{S}$ whose general properties are expected to differ only slightly from those of the state $s$. An important exception occurs when the perturbation drives the system across a phase boundary, where these properties change abruptly. Our goal is to identify and map out such phase boundaries by quantifying the distance between distributions of $s$ and distributions of $s'$ in {\em feature space}. In this feature space the distributions consist of embedding configurations of the model (microstates) represented as high-dimensional {\em feature vectors}.

A key aspect of our approach is the definition of the distance $d(s,s')$ between the distributions of microstates produced by the model. Each macrostate has a corresponding probability distribution of microscopic configurations generated by the model for a given parameter configuration. Consequently, $d(s,s')$ quantifies the difference between the distributions associated with the states $s$ and $s'$. To be broadly applicable in this context, the distance measure should satisfy three requirements: it should be (1) nonparametric, (2) applicable to high-dimensional spaces, and (3) computationally tractable. Gretton's {\em maximum mean discrepancy} (MMD) complies with these requirements, at a cost that scales quadratically with the number of microscopic configurations $D\gg N$ used to sample each state: i.e. $\mathcal{O}(D^2)$. In Sec.~\nameref{sec:method}, we review its construction and show that it admits an interpretation in terms of pair-correlation functions in feature space. A detailed comparison with alternative distance measures and existing methods for phase-transition detection is presented in Sec.~\nameref{sec:discussion}.

In practice, this strategy amounts to the pipeline illustrated in Fig.~\ref{fig:pipeline} and summarized in the following. {\em Exploration:} given an initial parameter set $\lambda$, we sample the corresponding state $s$ by generating $D$ distinct configurations. The same procedure is repeated for the state $s'$ associated to the modified parameter set $\lambda'$. {\em Embedding:} each one of the two states is then embedded into a feature vector $x=\Phi(s)$, with $\Phi:\mathcal{S}\to\mathbb{R}^{d}$ representing a predesigned map that sets the dimension $d$ (often much larger than the physical dimension) of the feature space. The latter entails a specific design choice and is generally not unique (see Sec.~\nameref{sec:method:embedding} for details). Once the embedding has been chosen, the bandwidth parameter $\sigma$ of the MMD can be determined from the data. It sets the distance scale in feature space at which states are compared, and the noise floor. {\em Comparison:} the probability distributions associated with the states $s$ and $s'$ are then compared by calculating their MMD in the feature space. The design of the feature embedding is the only system-specific component of the method. The design of the embedding is based on the structure of the system and may consist, for example, of spin configurations for the Ising model, center-of-mass trajectories for particle-based models, or power spectra for fields. Once the embedding has been specified, all subsequent components of the framework (including the MMD, kernel bandwidth selection, and parameter-space exploration) are system independent and share the same processing pipeline.

From a methodological perspective, our approach occupies an intermediate position between traditional order-parameter-based approaches and data-driven machine-learning methods. The former are straightforward to interpret, but rely on prior knowledge of the relevant observables and may therefore fail when suitable order-parameters are hard to find. The latter can automatically extract informative representations from data, but typically requires additional design choices like model architecture, training strategy, hyperparameter optimization, and data curation. Additionally, the emergent latent representations produced by the machine-learning algorithms are not guaranteed to admit any physical interpretation. By contrast, our framework requires only the design of a physically motivated embedding of states into feature vectors, With that we avoid the complexity of training machine-learning models. This design preserves a transparent connection between the microscopic configurations and the quantities used to detect behavioral transitions-boundaries, providing an automated and interpretable methodology for exploring complex systems. A detailed comparison with existing approaches is presented in the \nameref{sec:discussion}.

\subsection*{Outline}
\label{sec:intro:outline}

We verify the method on four systems, then discuss the relationship to existing methods, broader applicability, and limitations. The method itself, the pipeline, MMD, its pair-correlation interpretation, embedding design, and exploration strategies are explained in detail in the \nameref{sec:method} section.
\section*{Results}
\label{sec:applications}

We demonstrated our method on systems of increasing complexity: the Ising model (exact analytical benchmark), the logistic map (rich dynamical bifurcation structure), the Gray--Scott reaction--diffusion model (pattern formation), and a cellular Potts model with cytoskeletal activity (the motivating biophysical application). Model definitions, embedding constructions, and simulation details are given in \nameref{sec:method:applications}.

\subsection*{Ising model}
\label{sec:app:ising}

\begin{figure}[h]
  \includegraphics[width=\columnwidth]{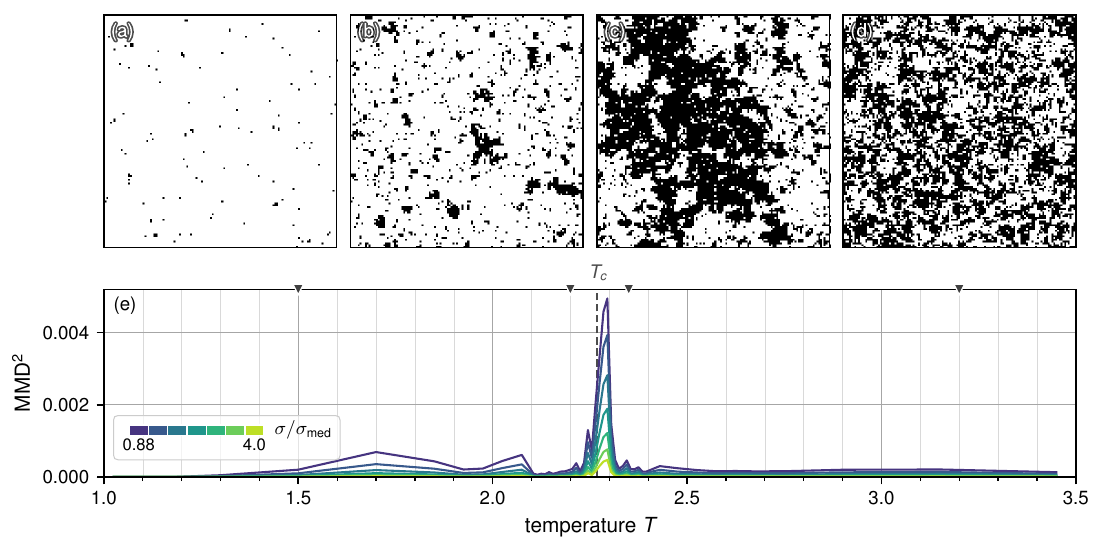}
  \caption{$\MMD^2$ between consecutive temperatures for the 2D Ising model.
    (a--d) Representative $128 \times 128$ spin configurations at
    $T = 1.50$, $2.20$, $2.35$ and $3.20$, ordered left to right; black and
    white are the two spin states. The markers on the upper axis of (e) give
    their positions along $T$.
    (e) Curves are Gaussian-kernel $\MMD^2$ values for seven $\sigma$-bandwidths of the kernel, going from dark to light for low to high $\sigma$ on a geometric scale. The inset colorbar gives $\sigma$ in units of $\sigma_{\mathrm{med}}$, the median pairwise distance between feature vectors (median heuristic, see \nameref{sec:method:kernel}). The dashed line marks the exact $T_c$, every retained bandwidth peaks on the same edge, centred at $T = 2.295$.}
  \label{fig:ising}
\end{figure}

We first benchmark our method against the 2D Ising model, for which an analytical solution with an exact critical temperature $T_c=2/\log(1+\sqrt{2}) \approx 2.269$ is known~\cite{onsager1944}. Our embedding is based on a $128\times 128$ square lattice from which we extract a $16 \times 16$ block located at the center of the lattice. Feature vectors are then constructed upon embedding this block into a $2^{8}$-dimensional vector of the form $x=\{S_{1},S_{2}\ldots\,S_{256}\}$, with $S_{i}$ ($i=1,\,2\ldots\,256$) the spins comprising the block (see \nameref{sec:method} for more details). To explore the different phenomena present in the system, we increase the temperature with $\delta T = 0.01$ across $2.10 \le T \le 2.41$ around $T_c$, and coarsening to $\delta T = 0.40$ far from the transition. For every consecutive temperature pair, we computed the raw $\MMD^2$ between the corresponding states $s_{T}$ and $s_{T+\delta T}$. Fig.~\ref{fig:ising} shows the $\MMD^2$ values over $T$ for a range of bandwidths $\sigma$ used in the MMD kernel. All curves peak on the same temperature edge between $T = 2.29$ and $T = 2.30$. This is an upward shift of $\approx 0.025$ from the exact $T_c$, which is of the order expected from finite-size effects at this system size.

The result can be interpreted as follows: below $T_c$, the system is mostly ordered, so the local blocks are dominated by a majority of up- or down-spins. The associated probability distribution is very narrow in feature space, as most blocks (and therefore vectors produced by the embedding) differ only slightly (think about this as a highly-localized Gaussian with some spread). Above $T_c$, the system is disordered, and the local blocks form an approximately uniform random distribution of spins, resulting in a highly heterogeneous distribution of features. The largest value of the MMD is found across the critical point, where the corresponding states change from ordered to disordered. This corresponds to the peak of the MMD.

\subsection*{Logistic map}
\label{sec:app:logistic}

Chaotic dynamical systems comprise another natural benchmark for our approach, thanks to their complex behavior, often featuring multiple bifurcations. Unlike thermal systems, where an analogous complexity originates from the interactions among large number of microscopic degrees of freedom, here it is rooted in the non-linear dynamics of a small number of variables. We consider the logistic map: $x_{t+1} = r\, x_t (1 - x_t)$, with $t\in\mathbb{N}$, $x_{t}\in[0,1]$ and $4>r>0$ as its parameter. It is studied for its rich bifurcation structure, consisting of period-doubling cascade, chaos and periodic windows, which are known to high numerical precision~\cite{tsuchiya1997complete,feigenbaum1978quantitative}.
In this case, feature vectors can be constructed by embedding the first four iteration of the map into a $4$-dimensional feature vector of the form $x=\{x_{t_{0}},x_{t_{0}+1},x_{t_{0}+2},x_{t_{0}+3}\}$, with $t_{0} \gg 0$ an initial time which excludes the initial transient regime of the map, and random initial conditions.

\begin{figure}[h]
  \includegraphics[width=\columnwidth]{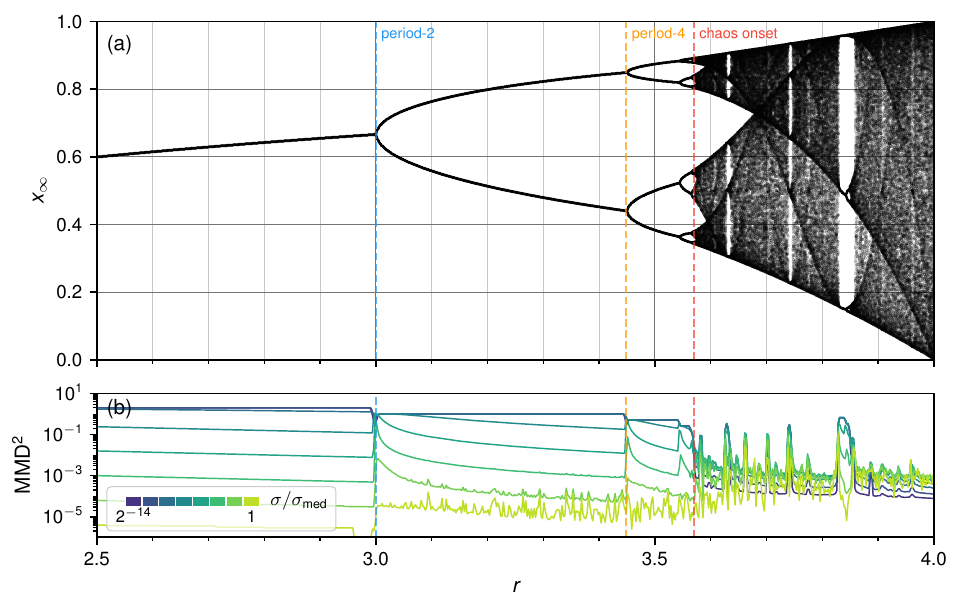}
  \caption{Bifurcation diagram of the logistic map (a) and MMD$^2$ distance (b) between consecutive $r$ values. Curves in the bottom panel are Gaussian-kernel MMD$^2$ for eight bandwidths spanning a geometric scale from narrow to wide, colored dark to light; the inset colorbar gives $\sigma$ in units of the median pairwise distance $\sigma_{\mathrm{med}}$. Dashed lines mark the thresholds from period-1 to period-2 (blue), period-2 to period-4 (orange), and period doubling to chaos-onset (red).
  }
  \label{fig:logistic}
\end{figure}

Fig.~\ref{fig:logistic}a shows the bifurcation diagram alongside the measured $\MMD^2$ between consecutive $r$ values given in \ref{fig:logistic}b. Unlike in the case of the Ising model, here the performance of the method is highly sensitive to the choice of the bandwidth parameter $\sigma$, which we evaluated over eight geometric scales. For the large values of $\sigma$ (light curves) the signal is noisy and only the most dramatic changes are visible, while for the small values of $\sigma$ (dark curves) the signal is more informative and the subtle bifurcation-structure (like period-doubling) can be observed. Narrow kernels are needed here because periodic orbits essentially carry a null measure in feature space. They are limit cycles with low variance. The consecutive parameter values produced orbits that sometimes differ only by a small continuous shift, so the kernel has to be narrow enough to resolve those differences.

The $\MMD^2$ signal is found to be capable to detect subtle changes in the attractor structure. The period-1 to period-2 bifurcation ($r = 3$) and the period-2 to period-4 bifurcation ($r \approx 3.449$) produce sharp spikes as the attractor doubles its support. The transition to chaos at $r \approx 3.570$ produces smaller spikes as the Feigenbaum accumulation point performs infinitely many period doublings as $r$ is increased, and becomes sub-resolution for the used $\delta r$-interval~\cite{feigenbaum1978quantitative}. A standout feature in the figure is the large spike at $r \approx 3.83$, which corresponds to the period-3 window. This is a behavior of the logistic map where the system abruptly transitions from chaos to a stable period-3 orbit and then back to chaos as $r$ is increased. The $\MMD^2$ signal captures this transition as a large spike, indicating a significant change in the distribution of states.

\subsection*{Gray--Scott model}
\label{sec:app:grayscott}

\begin{figure}[h]
  \includegraphics[width=\columnwidth]{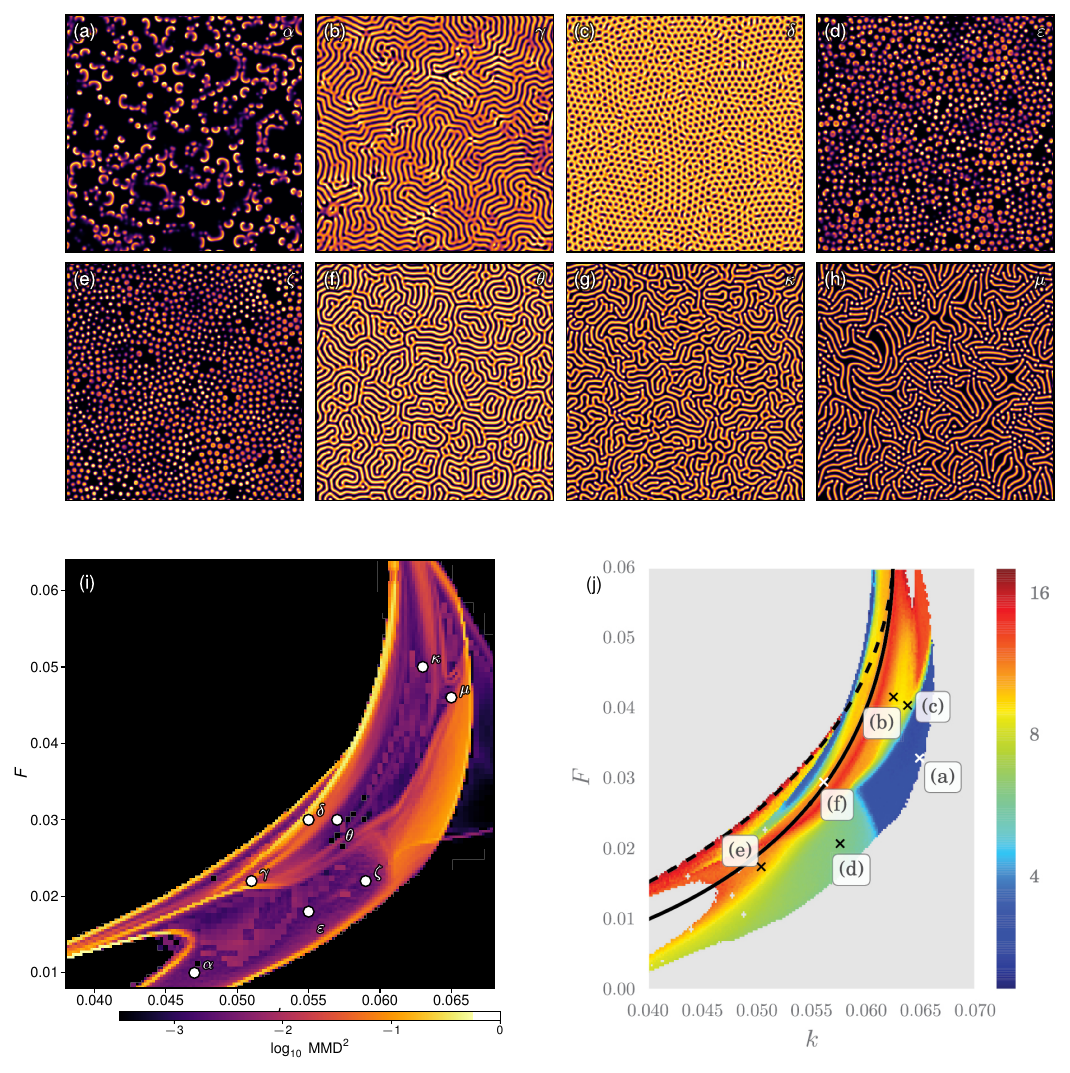}
  \caption{Gray--Scott transitions from a static power-spectrum embedding.
    (a--h) Representative final $v$ fields for the eight Pearson classes,
    labelled by their Greek symbols.
    (i) $\log_{10}\MMD^2$ field for neighbouring parameter
    points. White markers indicate the coordinates of the eight Pearson classes
    shown in (a--h).
    (j) Published information-geometric transition map for comparison,
    from Har-Shemesh \emph{et al.}~\cite{har2016information}. Specifically, this is the entropy of the blob size distribution obtained by their method.
  }
  \label{fig:grayscott_static_patterns}
\end{figure}

Systems of pattern-forming partial differential equations are a class of models for which the detection of phase boundaries can be complicated due to the difficulty of designing an order-parameter. Here we consider the Gray--Scott reaction--diffusion model, describing the kinetics of the chemical species $U$, $V$ and $P$, subject to the reactions
\begin{subequations}\label{eq:gray_scott_reaction}
\begin{align}
V&\xrightarrow{k}P\;,\\
U+2V&\xrightarrow{F}3V\;,
\end{align}
\end{subequations}
where $k$ is the rate of conversion of $V$ to $P$ and $F$ the rate at which $U$ is drained to feed $V$, hence $P$. As shown in Fig.~\ref{fig:grayscott_static_patterns}a--h, adjusting the parameters $k$ and $F$ gives rise to a large variety of patterns, corresponding to the configurations of the concentration of the species $V$. These were classified by Pearson~\cite{pearson1993} into twelve canonical types labelled $\alpha$ through $\mu$ (see Fig.~\ref{fig:grayscott_static_patterns}). Although visually well distinct, the lack of an order-parameter renders the identification and classification of these patterns a challenge requiring a carefully engineered collection of morphological measures~\cite{cross1993pattern,har2016information}.

To construct feature vectors, we integrate the Gray--Scott reaction--diffusion system over a $1024 \times 1024$ with random initial conditions and compute the radially averaged power-spectrum of the position-dependent concentration of the species $V$. This embedding, described in details in Sec.~\nameref{sec:method:applications}, yields a $32$-dimensional feature space from which we can reconstruct two-dimensional phase boundaries in the $(k,F)$-plane via a computation of the $\MMD$ between states associated with consecutive parameter values.

Fig.~\ref{fig:grayscott_static_patterns}i shows the $\log_{10}\MMD^2$ values for a square grid-sweep of $(F,k)$. Bright bands mark parameter edges where neighbouring static patterns have substantially different power spectra; dark regions are locally homogeneous under this embedding. Eight Pearson classes~\cite{pearson1993}, shown as white markers in the panel and as snapshots in Fig.~\ref{fig:grayscott_static_patterns}a--h, lie on distinct parts of this transition structure. In Fig.~\ref{fig:grayscott_static_patterns}j the information-geometric transition map is shown as reported by Har-Shemesh \emph{et al.}~\cite{har2016information}, which shows qualitative agreement to the map obtained by our method. In their approach, spatial configurations are first binarized using Otsu's method~\cite{otsu1979}, and then segmented to obtain a coarse-grained probability density function with Gaussian kernel density estimation. This distribution can then be employed to construct the Fisher information matrix, whose spectrum of eigenvalues is finally used to compare different solutions. Our method offers a simpler alternative to this pipeline, which is broadly applicable to a wide variety of systems.

\FloatBarrier

\subsection*{Cellular Potts model}
\label{sec:app:cpm}

To conclude this section, we present an application of our method to the cellular Potts model (CPM). Introduced by Graner and Glazier in the context of cell sorting, the CPM has since then became a standard computational framework for modeling multicellular systems, thanks to its flexibility, scalability and, being lattice-based, its natural propensity to be integrated with PDE solvers or implemented on graphical processing units (GPUs)~\cite{graner1992,glazier1993,merks2008,sultan2023}. Specifically, here we consider a recent extension of the CPM to confluent epithelial layers, as well as an explicit model of actin polymerization and tread-milling~\cite{durand2019,niculescu2015}.

This variant of the CPM has been recently explored in Ref.~\cite{bakker2026multiscale}, where it was shown to produce a variety of emergent phenomena, such as an activity-driven swarming-to-flocking transition, multiscale liquid crystal order and phenotypic hysteresis~\cite{bakker2026multiscale}. At the origin of this diverse set of behaviors is the ability of cells to collectively remodel the topology of their associated junction network via transformations known as {\em topological rearrangement processes of the first kind}, or T1 processes in short. These processes, first investigated in foams, consists of an exchange of neighbors, which allows cells to intercalate during convergent-extension~\cite{weaire1999,krommydas2026}. In the following, we address the questions: how is the emergent behavior reported in Ref.~\cite{bakker2026multiscale} affected by the ability of the cells to enter and exit the epithelial layer? Intrusion and extrusion processes comprise another class of topological rearrangements said of the {\em second kind}, or T2 in brevity~\cite{gudipaty2017epithelial}. These processes are instrumental to the renewal of tissues and have been linked with liquid crystal order and topological defects~\cite{saw2017}.

We focus on the two-dimensional parameter space $(T,\lambda_{\rm cyto})$, with $T$ a fluctuation allowance, analogous to the temperature in a Monte Carlo Markov chain (MCMC), and $\lambda_{\rm cyto}$ a dimensionless number expressing the rate of cytoskeletal polymerization, hence the tread-milling speed (see \nameref{sec:method} for a detailed description of the model). To investigate the role of T2 processes, we apply the following protocol. After an initial thermalization period we perturb the cell layer with an intense, but temporarily limited, series of T2 events that locally rewire the adjacency graph. We then let the cell layer relax until the effect of the T2 processes is no longer traceable. Feature vectors are constructed using two different embeddings: {\em 1)} the displacement of the cells' center of mass, reflecting the local motility of the {\em in silico} epithelium; {\em 2)} the cells' adjacency matrix of the cell-boundary network, whose nodes are the multicellular junctions, capturing its topology (see \nameref{sec:method} for details).

\begin{figure}[!ht]
  \includegraphics[width=\columnwidth]{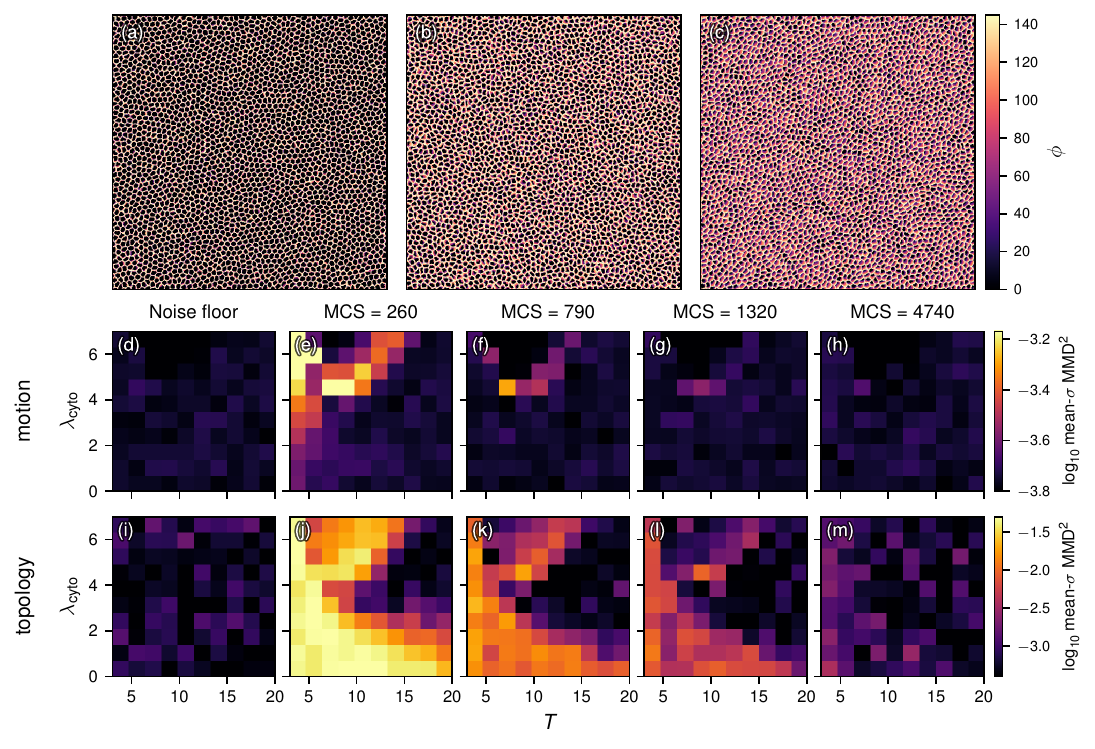}
  \caption{Time-dependent response of the cellular Potts model to a localised topological T2 perturbation (a fixed number of balanced cell intrusions and extrusions), over the $(\lambda_{\mathrm{cyto}}, T)$ plane at fixed $\Phi$. (a--c) Representative tissue configurations, showing the effective actin field $\phi$ (colour) with cell outlines overlaid, for the three regimes of the plane: (a) solid, $(T,\lambda_{\mathrm{cyto}}) = (10.56,\,0)$; (b) swarming, $(17.0,\,3.5)$; (c) flocking, $(10.56,\,7.0)$. (d--m) Rows are two embedding channels: center-of-mass displacement (Motion, top) and the cell-outline graph spectrum (Topology, bottom). Colour is $\log_{10}$ of the mean-$\sigma$ $\MMD^2$, on a single shared scale per row. The leftmost column (d,\,i) is the \emph{noise floor}: the $\MMD^2$ between independent replicas of the same parameter point in the unperturbed system, i.e.\ the intrinsic estimator and realisation variance. The four remaining columns (e--h, j--m) are the response, the $\MMD^2$ between the unperturbed and the perturbed distributions, measured at increasing numbers of Monte Carlo sweeps (MCS) after the perturbations.}
\label{fig:cpm_t2}
\end{figure}

Our analysis is summarized in Fig.~\ref{fig:cpm_t2}, where each row correspond to a specific embedding and time advances from left to right across the columns. The leftmost panels shows the $\MMD^2$ of two independent realizations of the unperturbed system, which sets the noise floor of the comparison. In the absence of a T2 perturbation, where the dynamics is solely governed by T1 processes, the $(T,\lambda_{\rm cyto})$ parameter space is organized in three phases: a solid phase, where cells oscillates about their equilibrium position, and two different ``liquid'' phases, characterized by swarming (i.e. undirected migration) and flocking (i.e. directed migration) respectively. This gives rise to a subtle interplay between motility and noise, as flocking is suppressed at high $T$ and swarming is suppressed at low $T$, where only a hysteresis loop exists between solid and flocking states~\cite{bakker2026multiscale}. After the T2 perturbation, by contrast, our analysis of the $\MMD^2$ reveals a burst in the motion signal at large $T$ and $\lambda_{\rm cyto}$ values, followed by a rapid relaxation back to the noise floor. The burst highlights the flocking-swarming phase boundary, where the long-range order of the flocking regime is most sensitive to the annealed disorder introduced by the T2 processes. On the other hand, the topology signal reveals that the healing dynamics of the perturbed layer depends upon the local motility of the cells: it is faster in regimes where cells are more motile and slower at low $T$ and $\lambda_{\rm cyto}$ values, where cells are nearly jammed and disorder cannot rapidly anneal. Because the absolute topological signal is partly inflated by the baseline's own slow relaxation in the same regime, this rate variation is read from the decay of the response over time rather than from its absolute magnitude: a static baseline effect does not heal, whereas the T2 imprint does.

Taken together, these measurements show that our method detects and quantifies the effect of a topological perturbation on a complex active tissue purely through changes in the embedded feature distributions, and, moreover, resolves how the tissue's ability to repair that perturbation depends on its dynamical state --- an order-parameter-agnostic probe of local rearrangeability.

\section*{Discussion}
\label{sec:discussion}

\subsection*{Limitations and scope}

Our method replaces the choice of an order-parameter with the choice of an embedding $\Phi:\mathcal{S}\to\mathbb{R}^d$. This is a broader and more general assumption about what order might be found in the system: an order-parameter specifies exactly what should be measured, whereas an embedding specifies only which aspects of the system states should be retained. Nevertheless, the embedding must contain sufficient information to capture the phenomena of interest; a poorly designed embedding may still miss transitions that a suitable order parameter would detect. Using the full system state as a feature vector is generally impractical because the resulting high dimensionality requires an infeasible amount of them to compute MMD values with high signal. In practice, moderately high-dimensional embeddings ($d\sim10^1$--$10^3$) designed with domain knowledge provide a useful compromise. Another important point on the scope of the method is that it is designed for \emph{detection}, rather than automatic \emph{classification}, of phases. The MMD identifies regions where the distribution of system states changes rapidly, thereby locating candidate phase boundaries, while leaving open the physical interpretation of the phases themselves. The method is therefore meant to guide physical investigation rather than replace physical insight.

\subsection*{Relation to existing methods}

Existing approaches differ in the assumptions they make and in the quantities they extract. Classical methods require a prescribed observable; information-theoretic methods generally require density estimation; supervised machine-learning methods require labelled data; unsupervised approaches may require training or dimensionality reduction; and topological methods only characterize changes in the topology of the distributions.

\emph{Information-theoretic methods.} Fisher-information approaches can successfully identify phase diagrams, as illustrated by the Gray--Scott model discussed above, but often rely on model-specific feature extraction. Mutual information has also been proposed as a transition indicator for spin models~\cite{wilms2011,iaconis2013}, yet its extrema do not necessarily coincide with transitions: in the two-dimensional Ising model, both Shannon and R\'enyi mutual information peak in the high-temperature paramagnetic phase~\cite{wilms2011}. Similar results were found for the Berezinskii--Kosterlitz--Thouless (BKT) transition~\cite{barnett2013}. More generally, entropy- and mutual-information-based quantities are difficult to compute in continuous, high-dimensional spaces without density estimation; the cited works circumvent this using model-specific techniques that do not necessarily generalizes~\cite{wilms2011,barnett2013}. Permutation entropy~\cite{bandt2002} is another approach, which avoids density estimation, but is restricted to one-dimensional time series. Model sloppiness~\cite{transtrum2015perspective} also uses the beforementioned Fisher information, but identifies parameter directions to which the model is most sensitive, rather than locating qualitative changes in behavior.

\emph{Neural-network methods.} The confusion scheme~\cite{vannieuwenburg2017} and supervised neural-network approaches more generally~\cite{carrasquilla2017} locate transitions through classification uncertainty, which requires labelled phases and trained networks. Unsupervised neural networks can avoid labels by learning latent representations~\cite{wetzel2017}, with reconstruction error used as an effective order parameter~\cite{ng2023anomaly,guo2023regression}. These methods introduce architectural and hyperparameter choices, and the resulting latent variables need not have a clear physical interpretation.

\emph{Training-free machine learning.} PCA and related approaches can reveal transitions through changes in principal components and explained variance~\cite{wetzel2017,wang2016,muzzi2024principal}; extensions based on the entropy of the PCA spectrum and intrinsic dimension provide additional transition signatures~\cite{panda2023pca}. Recent results showing that simple configuration-distance measures can compete with variational autoencoders~\cite{civitcioglu2025}; which supports that a general direct distribution comparison can be useful without using a model that is trained on data.

\emph{Topological data analysis.} Persistent homology and related TDA methods~\cite{leykam2023tda} detect changes in the topology of point clouds as a scale parameter is varied, and have been successfully applied to phase transitions in the Ising and XY models~\cite{PhysRevE.109.054305,sale2022}. TDA is complementary to our approach: it asks whether the \emph{topology} of the distribution changes, whereas MMD measures whether its overall \emph{shape} changes. Both can therefore be applied to the same system.

\emph{Distributional distances.} For parameter sweeps, a useful distance must be nonparametric, applicable to high-dimensional feature spaces without density estimation, and computationally efficient. The Kullback--Leibler divergence is asymmetric and can be problematic when applied to empirical distributions with differing supports. The Wasserstein distance~\cite{peyre2019computational} is nonparametric and geometrically meaningful, and was found to be a valid alternative to the MMD for our method. One reason we chose for MMD is due to the high performance parallisation possible for the numerical computations involved for the MMD compared to Wasserstein. What we found in the literature is that sample complexity can deteriorate strongly with feature-space dimension. In particular, convergence scales as $\mathcal{O}(D^{-1/d})$~\cite{manole2024sharp} in some cases, making finite-sample estimates unreliable and noisy for the high-dimensional feature spaces considered here. Entropic regularization can alleviate these limitations~\cite{cuturi2013sinkhorn}, and direct relations between Wasserstein and MMD exist~\cite{feydy2019}.
\section*{Materials and methods}
\label{sec:method}

\subsection*{Maximum Mean Discrepancy}
\label{sec:method:mmd}

Let $P$ and $Q$ be probability distributions on $\R^d$, and let
$k : \R^d \times \R^d \to \R$ be a positive-definite kernel function with
associated reproducing kernel Hilbert space (RKHS) $\mathcal{H}_k$. The
\emph{maximum mean discrepancy}~\cite{gretton2012} is defined as
\begin{equation}
  \MMD^2(P, Q) = \E_{x,x' \sim P}\!\bigl[k(x,x')\bigr]
                + \E_{y,y' \sim Q}\!\bigl[k(y,y')\bigr]
                - 2\,\E_{\substack{x \sim P \\ y \sim Q}}\!\bigl[k(x,y)\bigr].
  \label{eq:mmd_def}
\end{equation}
When $k(x,y)$ is a \emph{characteristic} kernel (a Gaussian radial basis function, for example), the MMD is a proper metric on distributions: $\MMD(P,Q) = 0$ only if $P = Q$. In the practical case where we have feature space distributions given by samples $\{x_i\}_{i=1}^m \sim P$ and $\{y_j\}_{j=1}^n \sim Q$, the biased empirical estimator is
\begin{equation}
  \widehat{\MMD}^2 = \frac{1}{m^2} \sum_{i,j} k(x_i, x_j)
                    + \frac{1}{n^2} \sum_{i,j} k(y_i, y_j)
                    - \frac{2}{mn} \sum_{i,j} k(x_i, y_j).
  \label{eq:mmd_estimator}
\end{equation}
The computational cost is $\mathcal{O}((m+n)^2 d)$, where for each of the $\mathcal{O}((m+n)^2)$ pairs we evaluate the kernel, which requires computing a $d$-dimensional distance. The dominant cost of this operation is the cross-term with $mn$ kernel evaluations. Since all pairwise evaluations can be computed in parallel, this step can be done efficiently by GPU batch operations.

An intuitive interpretation of the equation is that the first term measures the average similarity of $P$ to itself, the second of $Q$ to itself, and the cross-term the similarity between them. If $P$ and $Q$ occupy different regions of feature space, the cross-term is small (dissimilar points yield small kernel values), and $\MMD^2$ is large. Identical distributions yield $\MMD^2 = 0$.

\subsection*{Connection to pair-correlation functions}
\label{sec:method:paircorr}

We now show that the MMD has a formulation in terms of pair-correlation functions within and between distributions, which are the same objects as used in the statistical mechanics of liquids~\cite{hansen2013}. For kernels that depend only on pairwise distances, i.e.\ kernels of the form $k(x, y) = k(\|x - y\|)$, the bridge to the pair-correlation functions is produced by taking $r_{ij} = \|x_i-y_j\|$ into the density
\begin{equation}
  \grpq = \frac{1}{mn} \sum_{i,j} \delta(r-r_{ij}),
  \label{eq:cross_paircorr_hist}
\end{equation}
which can be interpreted as the normalized histogram of pair-distances in feature space. The cross-term from Eq~(\ref{eq:mmd_estimator}) can then be regrouped by distance as
\begin{equation}
  \frac{1}{mn} \sum_{i,j} k(x_i,y_j)
  = \int_0^\infty  \dd r\, k(r)
    \left[\frac{1}{mn} \sum_{i,j} \delta(r-r_{ij})\right] \,
  = \int_0^\infty \dd r\, k(r)\, \grpq
  \label{eq:cross_paircorr}
\end{equation}
where it is rewritten as an integral.
The self pair-correlation functions are defined similarly:
\begin{equation}
  \grpp = \frac{1}{m^2} \sum_{i,j} \delta(r - \|x_i - x_j\|), \qquad
  \grqq = \frac{1}{n^2} \sum_{i,j} \delta(r - \|y_i - y_j\|).
  \label{eq:self_paircorr}
\end{equation}
Substituting the expressions for the $PP$, $QQ$, and $PQ$ terms into
Eq~(\ref{eq:mmd_estimator}) results in
\begin{equation}
    \widehat{\MMD}^2 = \int_0^\infty \, \dd r\, k(r)
    \bigl[\grpp + \grqq - 2\,\grpq\bigr]
  \label{eq:mmd_paircorr}
\end{equation}
which states that the squared MMD is a weighted integral over the difference in pair-correlation structure, where the kernel $k(r)$ acts as a weighting function that selects which distance scales contribute.

There is a direct connection to liquid-state theory where the radial distribution function $g(r)$ describes the probability of finding a particle at distance $r$ from a reference particle~\cite{hansen2013}. Our $\grpp$, $\grqq$, and $\grpq$ distributions are the same object, in this case computed in \emph{feature space} rather than physical space. The self pair-correlations describe the internal structure of each distribution (analogous to the structure factor of a single-component fluid), while the cross pair-correlation describes how the two distributions relate to each other (analogous to partial structure factors in a binary mixture).

\subsection*{Kernel choice and multi-bandwidth analysis}
\label{sec:method:kernel}

The Gaussian radial basis function (RBF) kernel given by
\begin{equation}
  k(r) = \exp\!\left(-\frac{r^2}{2\sigma^2}\right)
  \label{eq:gaussian_kernel}
\end{equation}
is our default choice for $k(r)$. Its bandwidth $\sigma$ determines which distance scales in feature space contribute to the MMD: if too large, every kernel evaluation approaches the same constant, all distributions appear identical and $\MMD^2 \to 0$; if too small, the kernel resolves only nearest-neighbor fluctuations and $\MMD^2$ can be large regardless of whether the distributions genuinely differ. A natural default for $\sigma$ is the \emph{median heuristic}: the median of pairwise distances in a randomly sampled set of points from the distributions~\cite{gretton2012}. This sets $\sigma$ at the typical inter-point distance, avoiding the two failure modes mentioned.

The pair-correlation decomposition allows for another perspective on the role of the bandwidth: $\sigma$ determines the broadness of the kernel, which determines which features of the pair-correlation difference $\grpp + \grqq - 2\grpq$ are amplified or suppressed. One could define \emph{bandpass kernels} that probe specific distance shells, e.g.\ displaced Gaussians $k(r) \propto \exp[-(r-r_0)^2/(2\sigma^2)]$, but these are not guaranteed to yield a proper metric ($\MMD^2$ can become negative) and additionally: probing ``scales'' in feature space has no guaranteed physical meaning. We therefore do not pursue them here.

\subsection*{Design of the embedding}
\label{sec:method:embedding}

The choice of embedding $\Phi : \mathcal{S} \to \R^d$ is the main design decision in the method. It determines how raw states $s \in \mathcal{S}$ produced by the system are represented as points $x = \Phi(s)$ in feature space, and therefore which transitions the method can detect. This section aims to elaborate on which decisions matter in the design of an embedding.

\subsubsection*{Representativeness of the sample}

The method compares distributions of system states. For this comparison to be meaningful, the empirical distribution $\mathsf{P}_\lambda$ at each parameter value $\lambda$ must provide a representative characterization of the system's dynamics at that parameter value. Achieving such representativeness requires three aspects of the sampling procedure to be considered: the initial condition, the propagation time, and the sampling interval.

\emph{Initial condition: selection of the attractor.}
Many dynamical systems exhibit multiple attractors at the same parameter value, and the initial condition determines the basin of attraction reached by the system. For example, in the Gray--Scott reaction--diffusion model, certain Pearson classes~\cite{pearson1993} do not emerge from some initial conditions, as in the case for spatially uncorrelated random fields. In such cases, the resulting sample may characterize a homogeneous solution rather than the unique pattern that can be reached for the specific parameter values. 

\emph{Propagation: convergence to the attractor.}
The system must be propagated for a sufficiently long time for transient dynamics to decay before states are being sampled. Otherwise the resulting distribution obtained in feature space may reflect the initial condition rather than the characteristic states found on the attractor. The required propagation time is system-dependent and may vary across parameter space, for example in the regions near transitions (critical slowing down is an example). From another perspective, the MMD framework can also be used to assess convergence directly: computing the MMD between consecutive time steps at fixed $\lambda$ provides a measure of the time evolution of the sampled distribution. The distance measured should decrease as the system approaches a stationary distribution and can therefore provide an empirical measure for equilibration (see \nameref{sec:discussion}). In some systems, computational constraints may make complete equilibration impractical, leading to unavoidable dependence on the initial condition.

\emph{Sampling protocol: statistical independence.}
Once the attractor has been reached by the system, the $D$ feature vectors should provide sufficiently independent samples from $\mathsf{P}_\lambda$. Consecutive observations from a dynamical system are generally correlated, which means that sampling them too closely in time produces fewer than $D$ effectively independent observations. The sampling interval should therefore be chosen relative to the autocorrelation time of the system. 

Together, these determine the conditions under which raw system states can be converted into representative feature vectors and meaningful feature distributions. They define the temporal and dynamical context in which the MMD-based measure is determined.

\subsubsection*{What goes into the embedding?}

The embedding $\Phi:\mathcal{S}\to\mathbb{R}^d$ maps raw system states to feature vectors. The space of possible embeddings is broad and may include, for example, center-of-mass displacement trajectories for particle or agent-based systems, power spectra of spatial fields, direct time-series sequences, or combinations thereof. At one extreme, the embedding may consist of the raw system states themselves, such as particle positions, trajectories, or spatial field snapshots. Such representations are general but can be too high-dimensional and noisy. At the other extreme, the embedding may consist of a single scalar observable, such as magnetization, mean-squared displacement, or total activity. This provides a compact representation but necessarily discards information, effectively reducing the analysis to a prescribed order parameter. Embedding design therefore requires a balance between representational richness, statistical tractability, and interpretability.

In practice, the embedding acts as a form of information compression: the system states are mapped onto a lower-dimensional feature space that retains aspects expected to be relevant to the phenomena of interest. Domain knowledge can be used to identify and remove redundant or irrelevant information, but each such choice introduces assumptions about which properties of the system are important. Several general considerations are relevant:

\emph{Symmetries.} The embedding can incorporate known symmetries of the system, including translational invariance, rotational symmetry, reflection symmetry, or scale invariance. Which symmetries are appropriate depends on both the system and the phenomenon under investigation. For spatially extended systems, for example, isotropy can be imposed by radially averaging the power spectrum, thereby reducing the two-dimensional Fourier transform to a one-dimensional function of the wavenumber $k$, at the cost of discarding angular information.

\emph{Temporal structure.} Temporal information can be used by stacking observations from different times into a single feature vector. The window length and sampling interval then determine the range of temporal scales represented by the embedding; dynamics occurring on timescales shorter than the sampling interval are not resolved. For a scalar observable $s_t$ sampled at times $t=0,\ldots,d-1$, this corresponds to $\Phi(s)=[s_0,s_1,\ldots,s_{d-1}]$. The temporal window should therefore be chosen according to the relevant dynamical timescales.

\emph{Spatial resolution.} For field-based embeddings, the spectrum can be computed either over the entire field or over tiled smaller regions. One method we use for this when applying a Hann window to a tile before a Fourier transform, which suppresses spectral leakage at boundaries~\cite{harris1978}. Tiled or subgrid embeddings reduce computational cost and can increase sensitivity to local spatial structure, but come at the expense of the loss of information about long-range correlations. An advantage is that tiles can be treated as separate samples in some cases, increasing the number of samples $D$ and thereby allowing higher-dimensional embeddings without incurring the concentration-of-measure limitations discussed in \nameref{sec:method}. This gain comes at the cost of discarding correlations between distant regions, which can be relevant to some phenomena.

These choices are trade-offs that sacrifice information about the phenomena for computational tractability. Enforcing symmetries in the embedding reduces the feature dimension $d$ but can discards information. Likewise, the temporal and spatial scales selected by the embedding define the range of dynamics and correlations that can be detected: processes faster than the sampling interval or extending beyond the spatial scale are invisible to the following MMD measurements. Embedding design therefore sets assumptions about the scales and symmetries at which the relevant phenomena are expected to appear.

For example, single-cell center-of-mass trajectories can simultaneously capture changes at the single-cell scale, such as individual motility patterns, and at the system scale, such as collective flocking versus swarming. However, they may fail to detect phenomena that emerge predominantly at intermediate scales. A system in which groups of approximately six neighboring cells move collectively, while neither the individual-cell dynamics nor the global motion changes substantially, provides a simple example of a transition that could remain invisible to such an embedding.

\subsubsection*{Embedding dimensionality}

The embedding dimensionality $d$ determines the amount of information about the system states $s\in\mathcal{S}$ that can be represented in the feature vector. Increasing $d$ can therefore increase the expressive power of the embedding, but comes at a statistical cost. In high-dimensional spaces, pairwise distances tend to concentrate around their mean: for $D$ points in $\mathbb{R}^d$, the ratio between the standard deviation of pairwise distances and their mean decreases as $\mathcal{O}(1/\sqrt{d})$ under broad conditions~\cite{boucheron2013}. This phenomenon, commonly referred to as \emph{concentration of measure}, can reduce the signal in distance-based methods. In particular, when the distances between feature vectors become less precise, the MMD measure becomes blind to the structure of the distributions that are being compared.

Due to this property, increasing the feature vector dimensionality generally requires a corresponding increase in the number of samples $D$ in order to define a distribution with sufficient statistical resolution. Feature vector dimensionality and sample size should therefore be tuned together: increasing $d$ without increasing $D$ may cause the gain in representational richness to be offset by poor statistical sampling. The relationship between $D$ and $d$ depends on the system, the embedding, and the distributions being compared, and should therefore be assessed empirically for each application (see Sec.~\nameref{sec:applications}).

\subsubsection*{Effective expressivity of feature-space dimensions}

Since the Gaussian RBF kernel which we use as our default kernel is isotropic, it assigns the same metric scale to all dimensions of the feature space. Due to this the contribution of each feature to the kernel is determined by its relative magnitude. This can be a problem if one dimension exhibits variations that are an order of magnitude larger than those of the other dimensions. For example, it can dominate the squared Euclidean distance $|x_i-y_j|^2$, leaving the other dimensions with little influence on the resulting MMD measure. Due to this, the MMD may have reduced sensitivity to transitions that primarily manifest along low-amplitude directions of the feature space.

Consider, for example, a power-spectrum embedding in which the low-$k$ modes carry substantially larger amplitudes than the high-$k$ modes, while the transition of interest primarily reorganizes the high-$k$ tail. The dominant low-$k$ components then largely determine the computed pairwise distances, potentially masking changes in the higher-$k$ components. When the embedding is known to contain coordinates with substantially different characteristic magnitudes, this imbalance can be addressed, for example by rescaling the coordinates, applying a logarithmic transformation, or using a kernel with dimension-dependent bandwidths. Whether such rescaling is necessary depends on the system and the embedding and should be assessed empirically, for example by examining the characteristic variances and magnitudes of the individual feature-space dimensions, which is recommended.

\subsubsection*{Multi-embedding analysis}

To mitigate the limitations of any individual embedding, multiple embedding strategies can be applied in parallel. For example, one embedding may encode center-of-mass displacements and therefore emphasize temporal dynamics, another may use Fourier-based shape descriptors to characterize morphology, and a third may encode graph connectivity to capture topological structure. Comparing the resulting MMD signals provides information about how a transition manifests across different aspects or scales of the system. Disagreement between embeddings can indicate that a change is localized to particular dynamical, morphological, or topological features, while consistent signatures across multiple embeddings provide complementary evidence that the detected change is not specific to a particular representation. Multi-embedding analysis can therefore serve both to mitigate representation-dependent blind spots and to characterize the distinct physical features associated with a detected transition.

\subsection*{Model systems and embeddings}
\label{sec:method:applications}

In the following we review the four models used in Sec.~\nameref{sec:applications}.

\subsubsection*{Ising model}
\label{sec:method:apps:ising}

The two-dimensional Ising model on a square lattice is a standard statistical-physics model of ferromagnetism. Each lattice site hosts a spin $S_i = \pm 1$, whose probability distribution is determined by the Hamiltonian
\begin{equation}
H = -J \sum_{\langle ij \rangle} S_i S_j\;,
\end{equation}
where $J > 0$ is the coupling constant and the sum is over nearest-neighbor pairs. The model exhibits a phase transition from a high-temperature paramagnetic phase to a low-temperature ferromagnetic phase, whose exact critical temperature is given by $T_c = 2/\ln(1+\sqrt{2}) \approx 2.269$~\cite{onsager1944,kramers1941}.

We simulated on a square lattice of size $L = 128$ via Metropolis Monte Carlo. The embedding was a centered $16 \times 16$ block of spins extracted from each snapshot, with a $\mathbb{Z}_2$ gauge fix applied per snapshot to remove the global spin-flip degeneracy, producing a feature vector $x=\{S_1, S_2, \ldots\,S_{256}\}$. At each temperature we drew $D = 8192$ such blocks from the Monte Carlo chain, and for every consecutive temperature pair $\mathsf{P}_\lambda$ and $\mathsf{P}_{\lambda'}$, where $\lambda = T$ and $\lambda' = T+\delta T$, we computed the raw $\MMD^2$ between the two distributions.

\subsubsection*{Logistic map}
\label{sec:method:apps:logistic}

For our analysis of the logistic map we focus on the parameter range $r \in [2.5, 4.0]$. For $r<2.5$, the dynamics quickly approaches the fix point $x^{*}=(r-1)/r$. For each $r$, we generated $D = 32{,}768$ trajectories from random initial conditions $x_0 \in [0,1)$, each equilibrated for a fixed amount of steps to avoid transients and then sampled for $d = 4$ consecutive iterates. The embedding designed for this system produces a feature vector for each trajectory as $x=\{x_{t_0}, x_{t_0+1}, x_{t_0+2}, x_{t_0+3}\}$, resulting in a $d$-dimensional vector for each of the $D$-trajectories, spanning a distribution in the $d$-dimensional space.

\subsubsection*{Gray--Scott model}
\label{sec:method:apps:grayscott}

In the Gray--Scott model~\cite{pearson1993}, the chemical reaction given in Eq.\eqref{eq:gray_scott_reaction} for the chemical species $U$ and $V$, translates in the following reaction-diffusion system for the associated concentrations $u=u(x,y)$ and $v=v(x,y)$, with $\{x,y\}\in\mathbb{R}^{2}$. That is
\begin{subequations}\label{eq:gs}
\begin{align}
\frac{\partial u}{\partial t} &= D_u \nabla^2 u - uv^2 + F(1 - u)\,,\\
\frac{\partial v}{\partial t} &= D_v \nabla^2 v + uv^2 - (F + k)v\,.
\end{align}
\end{subequations}
For each point in the two-dimensional parameter space we integrated the system on a $1024 \times 1024$ periodic domain from $8$ independent seeded initial conditions for a fixed amount of timesteps. First the equilibration time, which was found empirically to be the time it takes for patterns across the whole grid to stabilize, after which we sample the system states. Time evolution was done numerically with an explicit forward-Euler scheme with $\dd t=\dd x=\dd y=1$, where in these lattice units the diffusion coefficients were $D_u = 0.16$ and $D_v = 0.08$.

Feature vectors are constructed by embedding the $v$-field only, thus discarding the corresponding $u$-field. Each final $v$-field was partitioned into $128 \times 128$ tiles with four equally spaced offsets, giving $8 \times 8 \times 4 = 256$ tiles per snapshot. By using $8$ initial conditions per $\lambda$ we obtain $D = 2048$ samples per parameter point. For each tile we first take the Hann window and then compute the radially averaged power spectrum of the two-dimensional Fourier transform, retaining $32$ radial bins and discarding the mean-value bin, leaving us with feature vectors that have dimension $d = 31$.

\subsubsection*{Cellular Potts model with cytoskeletal activity}
\label{sec:method:apps:cpm}

In the CPM~\cite{graner1992,glazier1993} cells are represented as connected sets of pixels in a two-dimensional array. Each pixel stores two integer-valued fields. One is the cell label number, $\sigma_{i}\in \{1,\,2\ldots\,N\}$, with $N$ the total number of cells: a cell is defined as the set of pixels which share a common label. The other, $\phi_{i}\in\{1,\,2\ldots \Phi\}$, with $\Phi$ a pre-defined constant. The former assigns a common label to the pixels comprising a given cell, while the latter, introduced in Ref.~\cite{niculescu2015} as part of the so-called Act-model, reflects the density of the actin filaments forming the cell's lamellipodium. The dynamics is generated via Markov chain Monte Carlo method based on the Hamiltonian
\begin{equation}
  H =
  \underbrace{\sum_{\langle ij \rangle}\!J\bigl(\tau_{\sigma_i},\tau_{\sigma_j}\bigr)\bigl(1 - \delta_{\sigma_i \sigma_j}\bigr)}_{\text{adhesion}}
  + \underbrace{\lambda_{\mathrm{cell}}\sum_c (A_c - A_0)^2}_{\text{area constraint}}
  + \underbrace{\lambda_{\mathrm{cyto}}\sum_i \mathrm{GM}\!\left(\phi_i/\Phi \right)}_{\text{cytoskeletal activity}}\,,
  \label{eq:cpm_hamiltonian}
\end{equation}
and the fluctuations allowance $T$, playing the role of a temperature. The adhesion term sums over neighbouring site pairs across cell boundaries with contact energies $J$ that depend on the type of the cell. The area term penalizes deviations of each cell area $A_c$ from a target $A_0$ with stiffness $\lambda_{\mathrm{cell}}$. The last term, finally,  accounts for the cytoskeletal activity, with $\mathrm{GM}(\cdot)$ the geometric mean of the actin density over a Moore neighborhood of the $i$-th pixel in the same cell. Once a pixel is incorporated inside a cell, its $\phi_{i}$ value is initiated to $\Phi$ and then progressively decreased by one unit after each of the next iterations. This promotes a translation of the pixels towards regions of large $\phi_{i}$ values, effectively reproducing a tread-milling dynamics within individual cells.

The simulations were run on a $1024 \times 1024$ periodic lattice initialized as a confluent monolayer of $10\,864$ cells (mean area $A_0 = 96.51$ px$^2$), with contact energies $J_{\text{cell-cell}} = 16$ and $J_{\text{cell-medium}} = 10$, area term $\lambda_{\mathrm{cell}} = 1.036$, and the geometric-mean Act model with activity memory fixed at $\Phi = 145$. We explored the two-dimensional plane spanned by the cytoskeletal activity $\lambda_{\mathrm{cyto}} \in [0, 7]$ and the fluctuation temperature $T \in [3, 20]$ on a grid at this fixed $\Phi$. Along the $\lambda_{\mathrm{cyto}}$ axis the tissue crosses from an \emph{swarming} regime to collectively aligned \emph{flocking}, while $T$ sets the level of the effective noise in the system~\cite{bakker2026multiscale}.

T1 processes arise naturally during phase-space sampling of the \emph{in silico} epithelial layer. T2 processes, in contrast, can be externally induced by either setting the target area of a selected cell to zero (cell extrusion) or inserting a new cell at the location of a randomly selected three-fold vertex in the junction network~\cite{puggioni2025collective,gudipaty2017epithelial}. To characterize the response of the tissue to externally induced T2 processes, we used a three-phase protocol. First, the system was equilibrated for $512$~MCS. During the subsequent $800$~MCS, a balanced turnover of $1000$ cell extrusions and $1000$ cell insertions (approximately $18\%$ of the cells) was introduced in $20$ rounds separated by $40$~MCS. The tissue was then sampled over a range of MCS during the measurement phase. A matched \emph{baseline} (T1-only) simulation was run for the same total pre-measurement time without externally induced T2 processes. The difference between the two simulations therefore isolates the effect of the T2 perturbations from effects associated with the equilibration. Each parameter point was simulated in three to five independent replicas per arm, differing only in the pseudo-random Monte Carlo dynamics of the CPM.

We used two complementary embeddings designed to probe distinct aspects of tissue organization. The first is a \emph{center-of-mass displacement} embedding that characterizes cell motility. For each cell, a sequence of $32$ successive displacements, sampled every $16$~MCS, was represented by the corresponding speeds and turning angles,
$(v_1,\Delta\theta_1,\ldots,v_{32},\Delta\theta_{32})$, yielding a $d=64$ feature vector per cell and $D=10,864$ samples, corresponding to the number of cells. Here, $v_t$ denotes the displacement magnitude and $\Delta\theta_t$ the change in heading between consecutive steps. The representation is invariant under global rotations of the cell trajectory.

The second is a \emph{graph-spectrum} embedding designed to characterize tissue topology. For each snapshot, overlapping disks of diameter $128$~px were centered on an $8\times8$ base grid over the $1024\times1024$ field. The grid was replicated with sub-tile shifts of $0$, $32$, $64$, and $96$~px along each axis, resulting in $1024$ disks per snapshot. Within each disk, we constructed the local cell--cell connectivity graph, with multicellular junctions as nodes and cell--cell interfaces as edges weighted by their inverse lengths. The $k=64$ smallest eigenvalues of the normalized graph Laplacian were used as the feature vector, giving $d=64$ features. Pooling over four snapshots sampled during the measurement window yielded $D=4096$ samples per parameter point. In contrast to the center-of-mass embedding, this representation is sensitive primarily to topological rearrangements rather than cell motion.

\subsection*{Exploration strategies}
\label{sec:method:exploration}

The exploration strategy is fully decoupled from the detection procedure. Regardless of how parameter space is sampled, the output is a graph in which each node represents a parameter configuration and each edge is assigned the MMD between its two endpoints. We consider two complementary exploration strategies.

\emph{Grid sweep.} The parameter space is discretized along each axis, and simulations are performed at every point in the resulting Cartesian product. This strategy provides dense sampling of the parameter domain, but its computational cost grows exponentially with the number of parameter dimensions. It is therefore practical for one- or two-dimensional parameter spaces but rapidly becomes prohibitive as the dimensionality increases.

\emph{Adaptive mesh refinement}. A grid sweep of a system may spend many simulations inside homogeneous regions of the parameter space, while it could be that the information we are aiming to find is found in heterogeneity and is present on the boundaries between these regions. As the MMD values computed in this work detect inhomogeneity in parameter space, it can be used to decide which regions are homogeneous, and which are not.
Based on this we can explore the parameter space adaptively, using the methods of the local refinement schemes originally applied to hyperbolic partial differential equations (PDE)~\cite{berger1984,berger1989}. Here the measured $\MMD^2$ is used for our systems instead of the local error estimate for the PDEs. Starting from a coarse grid sweep, we subdivide the cells whose boundaries carry a large MMD, run simulations at these new parameter points, and repeat, until a pre-defined resolution is obtained. The cost of the sweep therefore scales with the phase boundaries rather than with the full volume of the parameter domain. One caveat is that repeated subdivision brings the endpoints of an edge closer together in parameter space, so wherever the system varies smoothly the MMD on refined edges shrinks along with the cells; and therefore the $\MMD^2$ itself shrinks too. It locates boundaries reliably, but magnitudes should be compared only between cells refined to the same degree.

\subsection*{Data and code availability}
\label{sec:method:data}

An implementation of the method, which includes GPU-accelerated
MMD kernels, is openly available at
\url{https://github.com/calvinbakker/agnostic/}
and archived with a citable DOI on Zenodo at
\url{https://doi.org/10.5281/zenodo.XXXXXXX}.
The simulation outputs and processed data underlying every figure in this
paper are likewise deposited at
\url{https://doi.org/10.5281/zenodo.XXXXXXX}.
The code is released under an OSI-approved open-source license.

\section*{Acknowledgments}
This work is partially supported by the ERC-CoG grant HexaTissue (C.C.B. and L.G.).


\begin{thebibliography}{10}

\bibitem{graner1992}
Graner F, Glazier JA.
\newblock Simulation of biological cell sorting using a two-dimensional
  extended {Potts} model.
\newblock Physical Review Letters. 1992;69(13):2013-6.
\newblock \href {http://dx.doi.org/10.1103/PhysRevLett.69.2013}
  {doi:10.1103/PhysRevLett.69.2013}.

\bibitem{glazier1993}
Glazier JA, Graner F.
\newblock Simulation of the differential adhesion driven rearrangement of
  biological cells.
\newblock Physical Review E. 1993;47(3):2128-54.
\newblock \href {http://dx.doi.org/10.1103/PhysRevE.47.2128}
  {doi:10.1103/PhysRevE.47.2128}.

\bibitem{lawson2018}
Lawson CD, Ridley AJ.
\newblock Rho {GTPase} signaling complexes in cell migration and invasion.
\newblock Journal of Cell Biology. 2018;217(2):447-57.
\newblock \href {http://dx.doi.org/10.1083/jcb.201612069}
  {doi:10.1083/jcb.201612069}.

\bibitem{gretton2012}
Gretton A, Borgwardt KM, Rasch MJ, Sch{\"o}lkopf B, Smola A.
\newblock A Kernel Two-Sample Test.
\newblock Journal of Machine Learning Research. 2012;13:723-73.

\bibitem{binkowski2018demystifying}
Bi{\'n}kowski M, Sutherland DJ, Arbel M, Gretton A.
\newblock Demystifying {MMD} {GANs}.
\newblock arXiv [Preprint]. 2018.
\newblock \href {http://arxiv.org/abs/1801.01401} {arXiv:1801.01401}.

\bibitem{liu2019jointly}
Liu J, Huang Y, Singh R, Vert JP, Noble WS.
\newblock Jointly embedding multiple single-cell omics measurements.
\newblock In: Algorithms in bioinformatics:... International Workshop, WABI...,
  proceedings. WABI (Workshop). vol. 143; 2019. p.~10.

\bibitem{borgwardt2006integrating}
Borgwardt KM, Gretton A, Rasch MJ, Kriegel HP, Sch{\"o}lkopf B, Smola AJ.
\newblock Integrating structured biological data by kernel maximum mean
  discrepancy.
\newblock Bioinformatics. 2006;22(14):e49-57.

\bibitem{alden2025signature}
Alden A, Horvath B, Issa Z.
\newblock Signature Maximum Mean Discrepancy Two-Sample Statistical Tests.
\newblock In: Signature Methods in Finance: An Introduction with Computational
  Applications. Springer; 2025. p. 161-95.

\bibitem{onsager1944}
Onsager L.
\newblock Crystal Statistics. {I}. {A} Two-Dimensional Model with an
  Order-Disorder Transition.
\newblock Physical Review. 1944;65(3--4):117-49.
\newblock \href {http://dx.doi.org/10.1103/PhysRev.65.117}
  {doi:10.1103/PhysRev.65.117}.

\bibitem{tsuchiya1997complete}
Tsuchiya T, Yamagishi D.
\newblock The complete bifurcation diagram for the logistic map.
\newblock Zeitschrift f{\"u}r Naturforschung A. 1997;52(6-7):513-6.

\bibitem{feigenbaum1978quantitative}
Feigenbaum MJ.
\newblock Quantitative universality for a class of nonlinear transformations.
\newblock Journal of statistical physics. 1978;19(1):25-52.

\bibitem{pearson1993}
Pearson JE.
\newblock Complex Patterns in a Simple System.
\newblock Science. 1993;261(5118):189-92.
\newblock \href {http://dx.doi.org/10.1126/science.261.5118.189}
  {doi:10.1126/science.261.5118.189}.

\bibitem{cross1993pattern}
Cross MC, Hohenberg PC.
\newblock Pattern formation outside of equilibrium.
\newblock Reviews of modern physics. 1993;65(3):851.

\bibitem{har2016information}
Har-Shemesh O, Quax R, Hoekstra AG, Sloot PM.
\newblock Information geometric analysis of phase transitions in complex
  patterns: the case of the Gray-Scott reaction--diffusion model.
\newblock Journal of Statistical Mechanics: Theory and Experiment.
  2016;2016(4):043301.

\bibitem{otsu1979}
Otsu N.
\newblock A threshold selection method from gray-level histograms.
\newblock IEEE Transactions on Systems, Man, and Cybernetics. 1979;9(1):62-6.

\bibitem{merks2008}
Merks RMH, Perryn ED, Shirinifard A, Glazier JA.
\newblock Contact-inhibited chemotaxis in de novo and sprouting blood-vessel
  growth.
\newblock PLOS Computational Biology. 2008;4(9):e1000163.
\newblock \href {http://dx.doi.org/10.1371/journal.pcbi.1000163}
  {doi:10.1371/journal.pcbi.1000163}.

\bibitem{sultan2023}
Sultan S, Devi S, Mueller SN, Textor J.
\newblock A parallelized cellular {Potts} model that enables simulations at
  tissue scale.
\newblock arXiv [Preprint]. 2023.
\newblock \href {http://arxiv.org/abs/2312.09317} {arXiv:2312.09317}.

\bibitem{durand2019}
Durand M, Heu J.
\newblock Thermally driven order-disorder transition in two-dimensional soft
  cellular systems.
\newblock Physical Review Letters. 2019;123(18):188001.
\newblock \href {http://dx.doi.org/10.1103/PhysRevLett.123.188001}
  {doi:10.1103/PhysRevLett.123.188001}.

\bibitem{niculescu2015}
Niculescu I, Textor J, de~Boer RJ.
\newblock Crawling and Gliding: {A} Computational Model for Shape-Driven Cell
  Migration.
\newblock PLOS Computational Biology. 2015;11(10):e1004280.
\newblock \href {http://dx.doi.org/10.1371/journal.pcbi.1004280}
  {doi:10.1371/journal.pcbi.1004280}.

\bibitem{bakker2026multiscale}
Bakker CC, Durand M, Graner F, Giomi L.
\newblock Multiscale order, flocking and phenotypic hysteresis in the cellular
  Potts model of epithelia.
\newblock arXiv [Preprint]. 2026.
\newblock \href {http://arxiv.org/abs/2605.15159} {arXiv:2605.15159}.

\bibitem{weaire1999}
Weaire D, Hutzler S.
\newblock The Physics of Foams.
\newblock Oxford: Oxford University Press; 1999.

\bibitem{krommydas2026}
Krommydas D, Carenza LN, Giomi L.
\newblock Collective epithelial migration mediated by the unbinding of hexatic
  defects.
\newblock eLife. 2026;14:RP105397.
\newblock \href {http://dx.doi.org/10.7554/eLife.105397}
  {doi:10.7554/eLife.105397}.

\bibitem{gudipaty2017epithelial}
Gudipaty SA, Rosenblatt J.
\newblock Epithelial cell extrusion: Pathways and pathologies.
\newblock In: Seminars in cell \& developmental biology. vol.~67. Elsevier;
  2017. p. 132-40.

\bibitem{saw2017}
Saw TB, Doostmohammadi A, Nier V, Kocgozlu L, Thampi S, Toyama Y, et~al.
\newblock Topological defects in epithelia govern cell death and extrusion.
\newblock Nature. 2017;544(7649):212-6.
\newblock \href {http://dx.doi.org/10.1038/nature21718}
  {doi:10.1038/nature21718}.

\bibitem{wilms2011}
Wilms J, Troyer M, Verstraete F.
\newblock Mutual information in classical spin models.
\newblock J Stat Mech: Theory Exp. 2011:P10011.
\newblock \href {http://dx.doi.org/10.1088/1742-5468/2011/10/P10011}
  {doi:10.1088/1742-5468/2011/10/P10011}.

\bibitem{iaconis2013}
Iaconis J, Inglis S, Kallin AB, Melko RG.
\newblock Detecting classical phase transitions with {R\'{e}nyi} mutual
  information.
\newblock Physical Review B. 2013;87:195134.
\newblock \href {http://dx.doi.org/10.1103/PhysRevB.87.195134}
  {doi:10.1103/PhysRevB.87.195134}.

\bibitem{barnett2013}
Barnett L, Lizier JT, Harr{\'e} M, Seth AK, Bossomaier T.
\newblock Information flow in a kinetic {Ising} model peaks in the disordered
  phase.
\newblock Physical Review Letters. 2013;111:177203.
\newblock \href {http://dx.doi.org/10.1103/PhysRevLett.111.177203}
  {doi:10.1103/PhysRevLett.111.177203}.

\bibitem{bandt2002}
Bandt C, Pompe B.
\newblock Permutation Entropy: {A} Natural Complexity Measure for Time Series.
\newblock Physical Review Letters. 2002;88:174102.
\newblock \href {http://dx.doi.org/10.1103/PhysRevLett.88.174102}
  {doi:10.1103/PhysRevLett.88.174102}.

\bibitem{transtrum2015perspective}
Transtrum MK, Machta BB, Brown KS, Daniels BC, Myers CR, Sethna JP.
\newblock Perspective: Sloppiness and emergent theories in physics, biology,
  and beyond.
\newblock The Journal of chemical physics. 2015;143(1).

\bibitem{vannieuwenburg2017}
van Nieuwenburg EPL, Liu YH, Huber SD.
\newblock Learning phase transitions by confusion.
\newblock Nature Physics. 2017;13:435-9.
\newblock \href {http://dx.doi.org/10.1038/nphys4037} {doi:10.1038/nphys4037}.

\bibitem{carrasquilla2017}
Carrasquilla J, Melko RG.
\newblock Machine learning phases of matter.
\newblock Nature Physics. 2017;13:431-4.
\newblock \href {http://dx.doi.org/10.1038/nphys4035} {doi:10.1038/nphys4035}.

\bibitem{wetzel2017}
Wetzel SJ.
\newblock Unsupervised learning of phase transitions: {From} principal
  component analysis to variational autoencoders.
\newblock Physical Review E. 2017;96(2):022140.
\newblock \href {http://dx.doi.org/10.1103/PhysRevE.96.022140}
  {doi:10.1103/PhysRevE.96.022140}.

\bibitem{ng2023anomaly}
Ng KK, Yang MF.
\newblock Unsupervised learning of phase transitions via modified anomaly
  detection with autoencoders.
\newblock Physical Review B. 2023;108(21):214428.
\newblock \href {http://dx.doi.org/10.1103/PhysRevB.108.214428}
  {doi:10.1103/PhysRevB.108.214428}.

\bibitem{guo2023regression}
Guo WC, He L.
\newblock Learning phase transitions from regression uncertainty: a new
  regression-based machine learning approach for automated detection of phases
  of matter.
\newblock New Journal of Physics. 2023;25(8):083037.
\newblock \href {http://dx.doi.org/10.1088/1367-2630/acef4e}
  {doi:10.1088/1367-2630/acef4e}.

\bibitem{wang2016}
Wang L.
\newblock Discovering phase transitions with unsupervised learning.
\newblock Physical Review B. 2016;94:195105.
\newblock \href {http://dx.doi.org/10.1103/PhysRevB.94.195105}
  {doi:10.1103/PhysRevB.94.195105}.

\bibitem{muzzi2024principal}
Muzzi C, Cortes RS, Bhakuni DS, Jeli{\'c} A, Gambassi A, Dalmonte M, et~al.
\newblock Principal component analysis of absorbing state phase transitions.
\newblock Physical Review E. 2024;110(6):064121.

\bibitem{panda2023pca}
Panda RK, Verdel R, Rodriguez A, Sun H, Bianconi G, Dalmonte M.
\newblock Non-parametric learning critical behavior in {Ising} partition
  functions: {PCA} entropy and intrinsic dimension.
\newblock SciPost Physics Core. 2023;6(4):086.
\newblock \href {http://dx.doi.org/10.21468/SciPostPhysCore.6.4.086}
  {doi:10.21468/SciPostPhysCore.6.4.086}.

\bibitem{civitcioglu2025}
\c{C}ivitcio\u{g}lu B, R{\"o}mer RA, Honecker A.
\newblock Phase determination with and without deep learning.
\newblock Physical Review E. 2025;111(2):024131.
\newblock \href {http://dx.doi.org/10.1103/PhysRevE.111.024131}
  {doi:10.1103/PhysRevE.111.024131}.

\bibitem{leykam2023tda}
Leykam D, Angelakis DG.
\newblock Topological data analysis and machine learning.
\newblock Advances in Physics: X. 2023;8(1):2202331.
\newblock \href {http://dx.doi.org/10.1080/23746149.2023.2202331}
  {doi:10.1080/23746149.2023.2202331}.

\bibitem{PhysRevE.109.054305}
Sun H, Panda RK, Verdel R, Rodriguez A, Dalmonte M, Bianconi G.
\newblock Network science: Ising states of matter.
\newblock Phys Rev E. 2024 May;109:054305.
\newblock Available from:
  \url{https://link.aps.org/doi/10.1103/PhysRevE.109.054305}. \href
  {http://dx.doi.org/10.1103/PhysRevE.109.054305}
  {doi:10.1103/PhysRevE.109.054305}.

\bibitem{sale2022}
Sale N, Giansiracusa J, Lucini B.
\newblock Quantitative analysis of phase transitions in two-dimensional {XY}
  models using persistent homology.
\newblock Physical Review E. 2022;105(2):024121.
\newblock \href {http://dx.doi.org/10.1103/PhysRevE.105.024121}
  {doi:10.1103/PhysRevE.105.024121}.

\bibitem{peyre2019computational}
Peyr\'{e} G, Cuturi M.
\newblock Computational Optimal Transport.
\newblock Foundations and Trends in Machine Learning. 2019;11(5--6):355-607.

\bibitem{manole2024sharp}
Manole T, Niles-Weed J.
\newblock Sharp convergence rates for empirical optimal transport with smooth
  costs.
\newblock The Annals of Applied Probability. 2024;34(1B):1108-35.

\bibitem{cuturi2013sinkhorn}
Cuturi M.
\newblock Sinkhorn Distances: Lightspeed Computation of Optimal Transport.
\newblock In: Advances in Neural Information Processing Systems (NeurIPS).
  vol.~26; 2013. p. 2292-300.

\bibitem{feydy2019}
Feydy J, S\'{e}journ\'{e} T, Vialard FX, Amari Si, Trouv\'{e} A, Peyr\'{e} G.
\newblock Interpolating between Optimal Transport and {MMD} using {Sinkhorn}
  Divergences.
\newblock In: Proceedings of the 22nd International Conference on Artificial
  Intelligence and Statistics (AISTATS). vol.~89 of PMLR; 2019. p. 2681-90.

\bibitem{hansen2013}
Hansen JP, McDonald IR.
\newblock Theory of Simple Liquids: With Applications to Soft Matter.
\newblock 4th ed. Academic Press; 2013.

\bibitem{harris1978}
Harris FJ.
\newblock On the Use of Windows for Harmonic Analysis with the Discrete Fourier
  Transform.
\newblock Proceedings of the IEEE. 1978;66(1):51-83.
\newblock \href {http://dx.doi.org/10.1109/PROC.1978.10837}
  {doi:10.1109/PROC.1978.10837}.

\bibitem{boucheron2013}
Boucheron S, Lugosi G, Massart P.
\newblock Concentration Inequalities: A Nonasymptotic Theory of Independence.
\newblock Oxford University Press; 2013.

\bibitem{kramers1941}
Kramers HA, Wannier GH.
\newblock Statistics of the Two-Dimensional Ferromagnet. {Part I}.
\newblock Physical Review. 1941;60(3):252-62.
\newblock \href {http://dx.doi.org/10.1103/PhysRev.60.252}
  {doi:10.1103/PhysRev.60.252}.

\bibitem{puggioni2025collective}
Puggioni L, Krommydas D, Giomi L.
\newblock Collective migration and topological phase transitions in confluent
  epithelia.
\newblock arXiv [Preprint]. 2025.
\newblock \href {http://arxiv.org/abs/2502.09554} {arXiv:2502.09554}.

\bibitem{berger1984}
Berger MJ, Oliger J.
\newblock Adaptive Mesh Refinement for Hyperbolic Partial Differential
  Equations.
\newblock Journal of Computational Physics. 1984;53(3):484-512.
\newblock \href {http://dx.doi.org/10.1016/0021-9991(84)90073-1}
  {doi:10.1016/0021-9991(84)90073-1}.

\bibitem{berger1989}
Berger MJ, Colella P.
\newblock Local Adaptive Mesh Refinement for Shock Hydrodynamics.
\newblock Journal of Computational Physics. 1989;82(1):64-84.
\newblock \href {http://dx.doi.org/10.1016/0021-9991(89)90035-1}
  {doi:10.1016/0021-9991(89)90035-1}.

\end{thebibliography}
\end{document}